\documentclass[sigconf,nonacm]{acmart}

\usepackage{pgfplots}
\pgfplotsset{compat=1.18}
\usetikzlibrary{positioning,arrows.meta,fit}

\newcommand{\looktap}{\textsf{looktap}}
\newcommand{\shcmd}[1]{\texttt{#1}}

\begin{document}

\title{looktap: A Compact Text Interface for LLM Agents to See and Operate Mobile Apps}

\author{Lakpriya Senevirathna}
\affiliation{%
  \city{Colombo}
  \country{Sri Lanka}}
\email{lakpriya1024@gmail.com}

\begin{abstract}
AI coding agents now write much of the code for mobile apps, but they rarely see the app they are building. Existing
mobile automation tools were built for test scripts and human testers. When an agent drives them, they return large
XML trees or full-size screenshots, need several calls per step, and take tens of seconds to start. Every call is
another model round trip, and every kilobyte returned stays in the agent's context. We present \looktap{}, an open-source
command-line tool that lets an agent read an iOS or Android screen as about one kilobyte of text, act on elements by
their visible label, and get the resulting screen back in the same call. It runs on iOS simulators, Android emulators
and real phones, needs no server and has no package dependencies. We compare \looktap{} with eight other tools
(Appium, Appium MCP, Maestro MCP, mobile-mcp, ios-simulator-mcp, MobileBuildMCP, idb and adb) on the same 12-step
scenario, 10 runs each, on an iPhone simulator, an Android emulator, a real iPhone and a real Android phone, with a
neutral oracle deciding whether each step worked. \looktap{} returned 747~B of text for the whole iOS scenario, against
14--154~KB for the other tools across both platforms, and needed the fewest or close to the fewest calls. Under a model
that charges each call one model round trip, it had the lowest agent time on all four devices. It was not the fastest
in raw device time everywhere, and we report where it lost. The benchmark also found that some tools reported success
for actions that never happened. The tool, the benchmark harness and the raw data are public.
\end{abstract}


\maketitle

\section{Introduction}

Large language model (LLM) coding agents such as Claude Code, Cursor, Codex and opencode edit code, run builds and
read test output in a loop~\cite{yao2023react}. For mobile apps that loop has a gap. The agent can build the app but
not use it: it cannot check whether a button appears, whether a form shows its validation error, or whether the app
crashed on launch. A human has to look at the phone and describe what they see.

Mobile automation tools already exist. Appium~\cite{appium}, Maestro~\cite{maestro}, idb~\cite{idb} and
adb~\cite{adb} drive simulators, emulators and devices, and several of them now come as Model Context Protocol (MCP)
servers~\cite{mcp} that agents can call~\cite{mobilemcp,appiummcp,iossimmcp,mobilebuildmcp}. These tools were
designed for test scripts, which do not pay for what a tool returns, or for people, who look at a screenshot once.
An agent pays in two ways. Each tool call is a model round trip that takes seconds, and everything a call returns
stays in the context window, where it costs tokens on every later turn and can make the model less accurate on long
contexts~\cite{liu2024lost}. A screen read that returns 100~KB of XML, or a step that needs a read before the action
and another read after it, is cheap for a script and expensive for an agent.

Work on agent-computer interfaces (ACIs) has shown that agents do better with interfaces built for them than with
interfaces built for humans~\cite{yang2024sweagent}. We apply that idea to mobile devices. This paper makes four
contributions:

\begin{enumerate}
  \item \textbf{Design principles} for a device interface aimed at LLM agents: a compact text screen, actions by
    label with no guessing, the observation folded into the action, verified results, and no setup
    (Section~\ref{sec:design}).
  \item \textbf{\looktap{}}, an open-source implementation of these principles for iOS simulators, Android emulators, real
    iPhones and real Android phones, as a CLI and as an MCP server (Section~\ref{sec:impl}).
  \item \textbf{A reproducible benchmark} of nine agent-facing mobile tools on four devices, with a neutral oracle,
    measuring context returned, calls, latency, reliability, setup time and memory (Section~\ref{sec:eval}).
  \item \textbf{Findings} for tool builders. Context size differs by two orders of magnitude between tools. Call
    count matters more to an agent than per-call latency. Some widely used tools report success for actions that did
    not happen.
\end{enumerate}

\section{Background and Motivation}
\label{sec:background}

\paragraph{The agent loop.} A coding agent alternates between a model turn and a tool call. For one step of work on a
device, such as ``tap Sign in and check the next screen'', the cost to the agent is roughly
\begin{equation}
  T_{\text{agent}} = \sum_{i} t_{\text{device},i} + c \cdot n_{\text{calls}},
  \label{eq:agent}
\end{equation}
where $t_{\text{device},i}$ is the time until call $i$'s effect is on screen, $n_{\text{calls}}$ is the number of
tool calls, and $c$ is the time for one model round trip. With current frontier models, $c$ is commonly a few seconds,
so it is often larger than $t_{\text{device}}$, which for a tap is 0.1--2~s. The context cost behaves similarly: what a
call returns is read once when it arrives and is then carried, and paid for, on every later turn of the session.

\paragraph{How existing tools present a screen.} Appium returns the platform's page source, an XML accessibility
hierarchy that is 40--125~KB for a single Settings screen in our measurements. MCP servers built on it, or on
\shcmd{uiautomator dump}, return JSON or XML of a similar size, often with a full-size screenshot inline
(39--270~KB of image). Most tools act on an element through an identifier or coordinates that come from a previous
read, so an action by label is two calls, and confirming the result is a third.

\paragraph{What an agent needs.} An agent needs to know which elements are on screen, what they say, and where they
are, in a form it can act on directly. It needs an action to fail loudly when it did not happen, because an agent
that is told ``success'' moves on. It also needs to be able to start without an installation step or a long-running
server, because agents open and close sessions often.

\section{Design}
\label{sec:design}

\looktap{} follows six principles.

\paragraph{P1. The screen as compact text.} \shcmd{looktap ls} prints one row per visible element: a short reference,
the element type, its position and size in points (iOS) or density-independent pixels (Android), its label, and its
value for fields and switches:

\begin{verbatim}
@1  Button     16, 285 358x54  General
@2  Button     16, 339 358x54  Accessibility
@3  TextField  33, 773 324x38  Search  = Search
\end{verbatim}

\noindent Containers that only group other elements are left out, the on-screen keyboard is one row, and unlabelled
buttons are listed as \shcmd{(no label)} so that they can still be tapped by reference. A typical screen is about 1~KB.
Screenshots are written to a file whose path is printed, so the agent opens the image only when it needs to.

\paragraph{P2. Act by label, never guess.} \shcmd{tap}, \shcmd{fill}, \shcmd{longpress}, \shcmd{scrollto} and \shcmd{wait} take
the label the agent just read. Matching tries an exact label first, then a prefix or substring that names exactly
one element. If more than one element matches, the command fails and lists the candidates, instead of tapping the
first one. A reference such as \shcmd{@7} is only valid while that element is still where the last \shcmd{ls} saw it; a
stale reference is an error, never a tap on whatever is now at that position.

\paragraph{P3. Fold the observation into the action.} Any action takes \shcmd{-{}-ls}, which waits for the screen to
settle and returns the new screen in the same call. The MCP server does this by default. A \shcmd{run} command batches
several steps into one call.

\paragraph{P4. Verify, don't assume.} Commands check their effect. \shcmd{fill} clears a field, types, reads the field
back, and retries (key by key, then by pasting) before it fails; a password field is checked by its length.
\shcmd{hidekb} exits with an error if the keyboard is still up. A tap whose point is covered by another element, such
as a toast, prints a warning. A system alert over the app, a locked device, and an app that died are reported as
such. The aim is that a zero exit code means the step happened.

\paragraph{P5. No setup.} \looktap{} is a single npm package with no dependencies. Platform helpers start on first use,
keep running in the background, and are replaced when \looktap{} is upgraded. Nothing is installed on simulators,
emulators or Android phones. A real iPhone is the exception, because iOS allows no other route: \looktap{} builds and
signs a small XCUITest runner for it on first use.

\paragraph{P6. From exploration to tests.} Every command is a plain shell call with an exit code, so a sequence an
agent used to explore the app can be saved as a flow file. \shcmd{expect} checks the screen, \shcmd{test} runs flow files
and emits JUnit reports for CI, and a failing flow leaves its screen text, screenshot, error logs and crash reports
behind. The same tool the agent explored with runs the regression test.

\section{Implementation}
\label{sec:impl}

\begin{figure}[t]
\centering
\begin{tikzpicture}[
  node distance=4mm and 3mm,
  box/.style={draw, rounded corners=2pt, align=center, font=\footnotesize, minimum height=7mm, inner sep=2pt},
  arr/.style={-{Latex[length=1.6mm]}, thick}]
  \node[box, minimum width=34mm] (agent) {LLM agent (shell or MCP client)};
  \node[box, below=of agent, minimum width=34mm] (cli) {\looktap{} CLI / MCP server\\(Node.js, zero dependencies)};
  \node[box, below=10mm of cli, minimum width=22mm] (dev) {XCUITest runner\\on the iPhone};
  \node[box, left=3mm of dev, minimum width=22mm] (sim) {\shcmd{looktap-sim}\\macOS helper};
  \node[box, right=3mm of dev, minimum width=22mm] (and) {\shcmd{looktap-server.jar}\\\shcmd{app\_process}};
  \node[box, below=of sim, minimum width=22mm] (isim) {iOS simulator};
  \node[box, below=of dev, minimum width=22mm] (iph) {iPhone};
  \node[box, below=of and, minimum width=22mm] (adev) {Android emulator\\or phone};
  \draw[arr] (agent) -- node[right, font=\scriptsize]{shell call} (cli);
  \draw[arr] (cli) -- node[above left, font=\scriptsize, pos=0.6]{socket} (sim.north);
  \draw[arr] (cli) -- node[right, font=\scriptsize, pos=0.45]{USB / Wi-Fi} (dev);
  \draw[arr] (cli) -- node[above right, font=\scriptsize, pos=0.75]{adb} (and.north);
  \draw[arr] (sim) -- (isim);
  \draw[arr] (dev) -- (iph);
  \draw[arr] (and) -- (adev);
\end{tikzpicture}
\caption{Architecture. The CLI talks to one long-lived helper per platform over JSON lines.}
\label{fig:arch}
\end{figure}
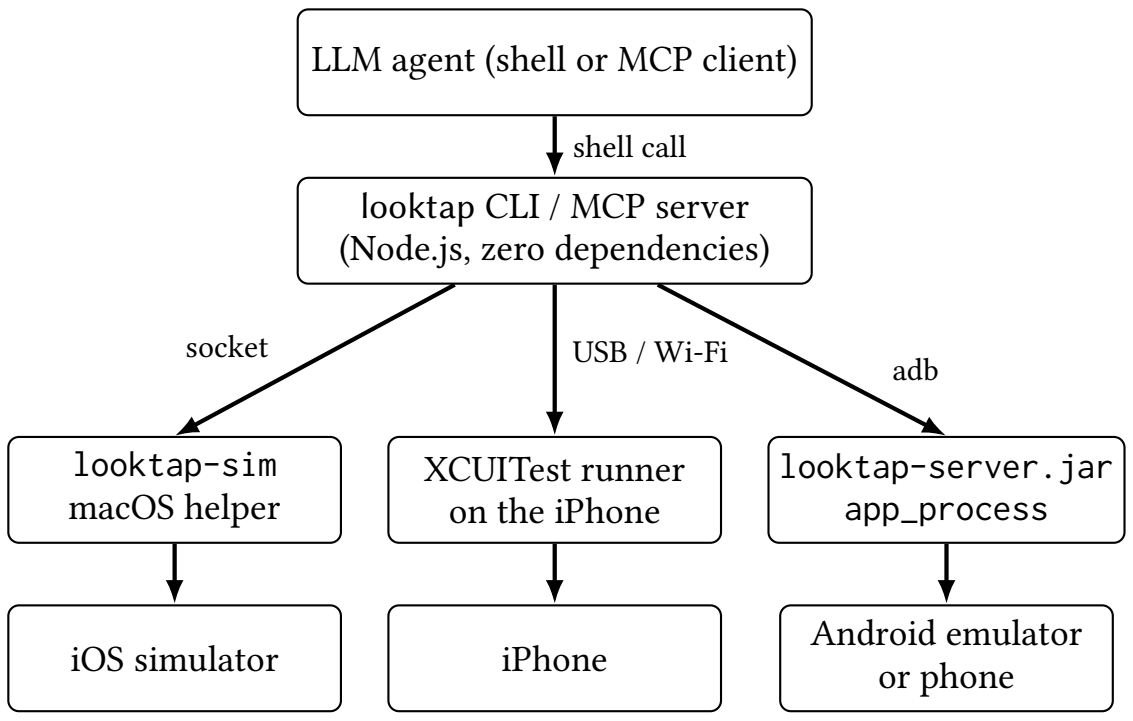

\looktap{} is written in JavaScript for Node.js~18 and later, about 8,300 lines with no npm dependencies, plus a native
helper per platform (Figure~\ref{fig:arch}). The CLI is published on npm as \shcmd{@looktap/cli} and the MCP server as
\shcmd{@looktap/mcp}, under the AGPL-3.0 licence.

\paragraph{iOS simulator.} \shcmd{looktap-sim} is an Objective-C macOS process that reads the simulator's accessibility
tree through Apple's simulator frameworks (CoreSimulator and AccessibilityPlatformTranslation) and sends touch and
keyboard events through SimulatorKit, the route \shcmd{idb} also uses. Up to Xcode~26 events go through SimulatorKit's
HID client. From Xcode~27 they go as XPC messages to the simulator's \shcmd{dtuhidd} service. Screenshots read the
simulator's framebuffer in process. Web content, which the accessibility tree often omits, is found by probing the
screen.

\paragraph{Android.} \shcmd{looktap-server.jar}, a 10~KB Java program, is pushed to \shcmd{/data/local/tmp} and started
with \shcmd{app\_process}. It keeps one UiAutomation connection open, so a screen read does not pay the idle wait of
\shcmd{uiautomator dump}, which was about 5~s after an animation on Android~16 in our measurements. Input, including
two-finger gestures that \shcmd{adb input} cannot do, goes through the same connection. If the helper cannot start,
\looktap{} falls back to \shcmd{uiautomator dump} and \shcmd{adb input}.

\paragraph{Real iPhones.} On a real iPhone, \looktap{} builds a 500-line XCUITest runner, signs it with the user's Apple ID
(a free one suffices), installs it, and reaches it over USB through usbmuxd, over the CoreDevice tunnel, or over
usbmuxd's Wi-Fi route, in that order. It re-signs the runner before a free signing certificate expires after seven
days. For phones on iOS~16 and earlier, which Xcode~27 no longer supports, \looktap{} implements the needed lockdown
services itself: it mounts the developer disk image, installs through \shcmd{installation\_proxy}, and starts the test
session through \shcmd{testmanagerd}.

\paragraph{Beyond the screen.} For debugging, \looktap{} also reads app logs since the last read, crash reports
(including Android low-memory kills), CPU, memory and frame timing, and records video. It can also set location,
appearance, text size, permissions, network state and biometrics on simulators and emulators. A
\shcmd{capabilities} command reports which commands the current device supports and why the others are missing.

\paragraph{Agent integration.} Agents with a shell use the CLI directly; a skill file describes the commands for Claude
Code and similar agents, so no tool definitions are added to the context. Clients without a shell use the MCP
server, whose 16 tools add about 10~KB of definitions.

\section{Evaluation}
\label{sec:eval}

We ask five questions about agent-facing mobile tools:
\textbf{RQ1} How much text does each tool return to the agent?
\textbf{RQ2} How many calls does each need, and what is the resulting agent time?
\textbf{RQ3} How fast is each on the device?
\textbf{RQ4} How reliably does each do what it reports?
\textbf{RQ5} What does each cost to start and to run?

\subsection{Method}

\paragraph{Tools.} We included every agent-facing mobile tool we could run on one Mac: \looktap{} as a CLI and as an MCP
server, mobile-mcp 1.0.11~\cite{mobilemcp}, Maestro 2.11.0 through its MCP server~\cite{maestro}, Appium
MCP~1.97.1~\cite{appiummcp}, Appium~3.5.2 over W3C HTTP~\cite{appium} (the same installation Appium MCP uses, so only
the MCP layer differs), ios-simulator-mcp~2.1.0~\cite{iossimmcp}, MobileBuildMCP~2.7.1~\cite{mobilebuildmcp}, and the
raw baselines idb~1.7.3~\cite{idb} and adb~36.0.0~\cite{adb}.

\paragraph{Devices.} An iPhone~14 simulator (iOS~26.0) and a Pixel~9a emulator (Android~16) with \looktap{}~0.2.1, and two
real phones over USB with \looktap{}~0.4.0: an iPhone~14~Pro (iOS~26.0) and a Samsung Galaxy~A06 (Android~16, One~UI). All
runs used one Apple M3 Pro Mac on macOS~26.5.2, between 16 and 18 October 2026.

\paragraph{Scenario.} Each tool did the same 12 steps in the system Settings app, which needs no sign-in and changes
nothing real: launch the app, read the screen, tap by label, go back, tap at coordinates, swipe, scroll to a label,
fill a field, take a screenshot, press Home, open a URL, and terminate the app. Each step was run 10 times per tool.
Totals compare only the steps every tool on that device can do: 8 on the iOS simulator, 11 on the Android emulator,
and all 12 on the real phones.

\paragraph{Driving like an agent.} MCP servers ran over stdio with \shcmd{tools/call}; CLIs ran as one process per
step. When a tool cannot act on a label, the step first reads the screen and acts on what it found, and that read
counts as a call.

\paragraph{Neutral oracle.} A step passed only if an oracle independent of the tool saw its effect within 8~s:
\shcmd{idb ui describe-all} on the iOS simulator; on the real iPhone, the phone's screen captured over USB and read with
Apple's text recognition; on Android, \shcmd{dumpsys} (the resumed activity, fragments, view tree and search results).

\paragraph{Measures.} \emph{Reaction time} is the time until the oracle saw the result; we report medians. \emph{Text
returned} is the bytes of every tool result as the agent receives it, with screenshots counted apart.
\emph{Agent time} applies Eq.~\ref{eq:agent} with $c=2$~s. \emph{Setup} is the time from starting the tool to its
first screen read. Memory was sampled with \shcmd{ps} every 250~ms over the tool's process tree and any helpers it left
running, and once a second inside the Android device.

\paragraph{Fair start.} Before each tool, the simulator or emulator was rebooted, the previous tool's processes were
stopped, and the run waited for the Mac to return to its idle load. The real phones could not be rebooted without
stopping at the passcode, so every helper left by the previous tool was stopped instead. Resets between steps used
plain \shcmd{simctl}, \shcmd{adb} or \shcmd{devicectl} and were not timed. A step was re-run only when the benchmark itself
was at fault, and each such re-run is listed in the published reports. No step was re-run because a tool failed it.

\subsection{Results}

\begin{table*}[t]
\caption{Simulator and emulator results over the steps every tool can do (iOS: 8 steps; Android: 11). Reaction time
is the median per step, summed. Agent time adds 2~s per call. Passed counts every step the tool can do.}
\label{tab:sim}
\small\setlength{\tabcolsep}{4pt}
\begin{tabular}{l rrrrlrrr r}
\toprule
Tool & Reaction & Agent & Calls & Text & Screenshot & Passed & Setup & Tool defs & RAM peak/mean \\
\midrule
\multicolumn{10}{l}{\emph{iOS simulator (iPhone 14, iOS 26.0)}} \\
\looktap{} CLI         & 5.2 s & \textbf{21 s} & \textbf{8} & \textbf{747 B} & file path    & 100/100 & 0.5 s & none   & 117/40 MB \\
\looktap{} MCP         & 8.5 s & 25 s & \textbf{8} & 3.2 KB & 74 KB inline  & 100/100 & 0.5 s & 9.7 KB & 148/76 MB \\
Maestro MCP       & 12 s  & 30 s & 9  & 17 KB  & 236 KB inline & 120/120 & 18 s  & 9.7 KB & 650/287 MB \\
Appium MCP        & 16 s  & 36 s & 10 & 102 KB & 268 KB inline & 120/120 & 29 s  & 42 KB  & 657/275 MB \\
Appium            & 17 s  & 37 s & 10 & 41 KB  & 218 KB inline & 120/120 & 19 s  & none   & 641/239 MB \\
mobile-mcp        & 11 s  & 39 s & 14 & 24 KB  & 41 KB inline  & 120/120 & 7.6 s & 29 KB  & 226/86 MB \\
ios-simulator-mcp & \textbf{4.5 s} & 44 s & 20 & 17 KB & file path & 106/110 & 1.5 s & 11 KB & 234/65 MB \\
MobileBuildMCP    & 24 s  & 50 s & 13 & 36 KB  & 43 KB inline  & 100/100 & 3.4 s & 224 KB & 327/131 MB \\
idb               & 5.4 s & 59 s & 27 & 73 KB  & file path     & 104/120 & \textbf{0.2 s} & none & \textbf{55/17 MB} \\
\midrule
\multicolumn{10}{l}{\emph{Android emulator (Pixel 9a, Android 16)}} \\
\looktap{} CLI   & \textbf{4.4 s} & \textbf{28 s} & 12 & \textbf{1.2 KB} & file path & 110/110 & 0.9 s & none & 93/21 MB \\
\looktap{} MCP   & 13 s & 37 s & 12 & 7.9 KB & 104 KB inline & 110/110 & 0.7 s & 9.7 KB & 102/47 MB \\
Appium MCP  & 19 s & 49 s & 15 & 126 KB & 230 KB inline & 109/120 & 21 s & 42 KB & 228/95 MB \\
Appium      & 21 s & 51 s & 15 & 52 KB  & 225 KB inline & 112/120 & 17 s & none  & 168/69 MB \\
Maestro MCP & 38 s & 60 s & \textbf{11} & 14 KB & 186 KB inline & 117/120 & 22 s & 9.7 KB & 1569/225 MB \\
mobile-mcp  & 24 s & 62 s & 19 & 51 KB  & 39 KB inline  & 120/120 & 11 s & 29 KB & 1361/96 MB \\
adb         & 29 s & 63 s & 17 & 154 KB & file path     & 119/120 & 6.3 s & none & \textbf{33/12 MB} \\
\bottomrule
\end{tabular}
\end{table*}

\begin{table*}[t]
\caption{Real phones over USB, all 12 steps (\looktap{} 0.4.0). Tools that drive only simulators (ios-simulator-mcp,
MobileBuildMCP, idb) cannot run on the iPhone, and Maestro does not list it.}
\label{tab:dev}
\small\setlength{\tabcolsep}{4pt}
\begin{tabular}{l rrrrlrrr r}
\toprule
Tool & Reaction & Agent & Calls & Text & Screenshot & Passed & Setup & Tool defs & RAM peak/mean \\
\midrule
\multicolumn{10}{l}{\emph{iPhone 14 Pro (iOS 26.0)}} \\
\looktap{} CLI  & 63 s & \textbf{87 s} & \textbf{12} & \textbf{1.7 KB} & file path & 120/120 & \textbf{5.7 s} & none & \textbf{208/106 MB} \\
mobile-mcp & \textbf{60 s} & 104 s & 22 & 36 KB & 542 KB inline & 120/120 & 13 s & 29 KB & 372/249 MB \\
Appium     & 62 s & 106 s & 22 & 36 KB  & 497 KB inline & 119/120 & 12 s & none  & 374/220 MB \\
Appium MCP & 85 s & 113 s & 14 & 101 KB & 502 KB inline & 119/120 & 14 s & 42 KB & 552/327 MB \\
\looktap{} MCP  & 90 s & 114 s & \textbf{12} & 14 KB & 308 KB inline & 120/120 & 8.8 s & 10 KB & 280/199 MB \\
\midrule
\multicolumn{10}{l}{\emph{Samsung Galaxy A06 (Android 16)}} \\
\looktap{} CLI   & 12 s & \textbf{38 s} & 13 & \textbf{1.0 KB} & file path & 120/120 & 1.4 s & none & 114/62 MB \\
\looktap{} MCP   & 19 s & 45 s & 13 & 8.9 KB & 58 KB inline  & 120/120 & \textbf{1.1 s} & 10 KB & 123/105 MB \\
Appium      & \textbf{11 s} & 51 s & 20 & 50 KB & 164 KB inline & 120/120 & 7.0 s & none & 404/313 MB \\
Appium MCP  & 23 s & 55 s & 16 & 121 KB & 169 KB inline & 120/120 & 8.7 s & 42 KB & 515/397 MB \\
adb         & 24 s & 64 s & 20 & 191 KB & file path     & 120/120 & 2.6 s & none & \textbf{61/50 MB} \\
Maestro MCP & 42 s & 66 s & \textbf{12} & 16 KB & 132 KB inline & 120/120 & 11 s & 9.7 KB & 1466/1094 MB \\
mobile-mcp  & 29 s & 89 s & 30 & 115 KB & 46 KB inline & 120/120 & 4.7 s & 29 KB & 307/256 MB \\
\bottomrule
\end{tabular}
\end{table*}

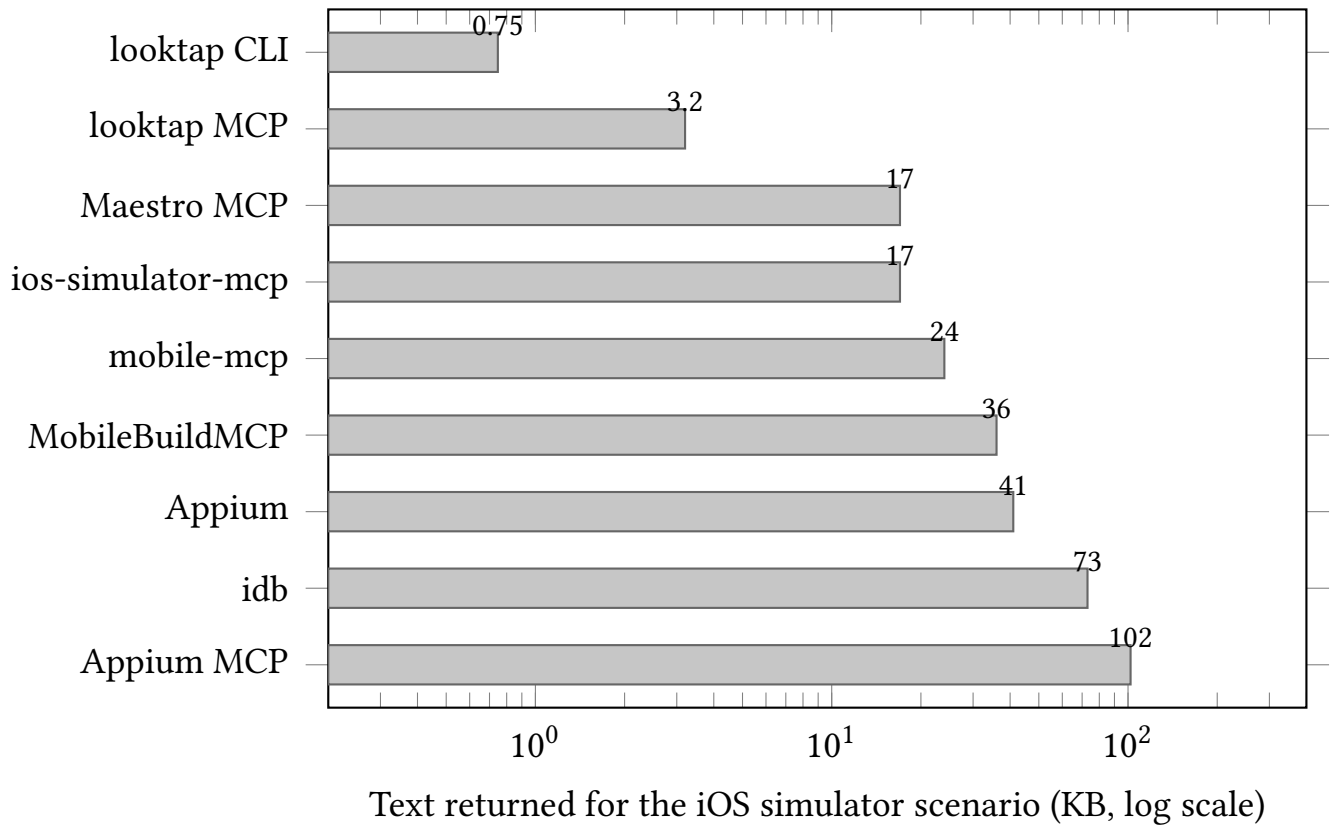
\begin{figure}[t]
\centering
\begin{tikzpicture}
\begin{axis}[
  xbar, xmode=log, log basis x=10, log origin=infty,
  width=0.95\columnwidth, height=62mm,
  xmin=0.2, xmax=400,
  xlabel={Text returned for the iOS simulator scenario (KB, log scale)},
  xlabel style={font=\footnotesize},
  symbolic y coords={Appium MCP,idb,Appium,MobileBuildMCP,mobile-mcp,ios-simulator-mcp,Maestro MCP,looktap MCP,looktap CLI},
  ytick=data, yticklabel style={font=\footnotesize},
  xticklabel style={font=\footnotesize},
  bar width=2.6mm, enlarge y limits=0.07,
  nodes near coords, nodes near coords style={font=\scriptsize},
  point meta=explicit symbolic]
\addplot[fill=gray!45, draw=black!60] coordinates {
  (0.747,looktap CLI) [0.75]
  (3.2,looktap MCP) [3.2]
  (17,Maestro MCP) [17]
  (17,ios-simulator-mcp) [17]
  (24,mobile-mcp) [24]
  (36,MobileBuildMCP) [36]
  (41,Appium) [41]
  (102,Appium MCP) [102]
  (73,idb) [73]
};
\end{axis}
\end{tikzpicture}
\caption{Text each tool returned to the agent over the 8 common iOS steps, excluding screenshots.}
\label{fig:bytes}
\end{figure}

\paragraph{RQ1: Context.} The \looktap{} CLI returned the least text on every device (Tables~\ref{tab:sim}
and~\ref{tab:dev}, Figure~\ref{fig:bytes}): 747~B for the iOS simulator scenario and 1.0--1.7~KB elsewhere, against
14--191~KB for the other tools. At a rough four bytes per token, that is about 200 tokens against 3,500--48,000. Most
of the difference comes from the screen read: one read of the same Settings screen returned 690~B from \looktap{}, 4--8~KB
from mobile-mcp, Maestro and ios-simulator-mcp, and 41--101~KB from Appium and Appium MCP. The \looktap{} MCP returns more
than its CLI because every action also returns the new screen (P3). Screenshots differ in the same way: the CLIs
return a path, while MCP servers put 39--542~KB of image into the context, depending on scaling and format.

\paragraph{RQ2: Calls and agent time.} The \looktap{} CLI needed 8 calls on the iOS simulator, the fewest, and 12--13
elsewhere, one more than Maestro MCP on Android, whose fill is a single call. Other tools needed up to 27 (idb) and 30
(mobile-mcp on the Samsung), mostly because acting on a label meant reading the screen first. With $c=2$~s the \looktap{}
CLI had the lowest agent time on all four devices: 21~s against 25--59~s on the iOS simulator, 28~s against
37--63~s on the emulator, 87~s against 104--114~s on the iPhone, and 38~s against 45--89~s on the Samsung.

The constant $c$ is an assumption, so we checked how much the ranking depends on it. Where another tool had a lower
reaction time, it also needed more calls, and \looktap{} remains ahead for any round trip longer than the break-even
$c^{*} = \Delta t_{\text{device}} / \Delta n_{\text{calls}}$: 0.06~s against ios-simulator-mcp on the simulator
($0.7~\text{s} / 12$ calls), 0.1~s against Appium on the iPhone, 0.3~s against mobile-mcp on the iPhone, and 0.14~s
against Appium on the Samsung. Model round trips are well above these values, so the ranking holds for any realistic
$c$ under Eq.~\ref{eq:agent}.

\paragraph{RQ3: Device latency.} Raw speed was close, and \looktap{} did not always win. On the emulator the \looktap{} CLI had
the lowest total reaction time (4.4~s); its screen read took 108~ms against 1.6--5.6~s for the other tools, because
its helper does not wait for the UI to go idle. On the iOS simulator, ios-simulator-mcp was faster in total
(4.5~s against 5.2~s), mainly because its fill took 0.5~s against \looktap{}'s 1.8~s, which reads the field back and
retries (P4). On the real iPhone, mobile-mcp (60~s) and Appium (62~s) were slightly faster than the \looktap{} CLI
(63~s), and on the Samsung Appium was faster (11~s against 12~s). The \looktap{} MCP was slower per action than the CLI
on every device, because each action waits for the screen to settle before returning it. On the real iPhone that
wait took 6--11~s per tap and put the \looktap{} MCP last in agent time.

\paragraph{RQ4: Reliability.} Both forms of \looktap{} passed every step they can do on every device. In the simulator and
emulator runs, \looktap{}~0.2.1 had no command to terminate an app, and none to press Home on iOS; both were added in
0.3.0 and used on the phones. Other tools failed steps, and several failures were \emph{silent}. On the Android
emulator, Appium's \shcmd{terminateApp} reported success while Settings was still running 8~s later, in 10 of 10 runs
through Appium MCP and 8 of 10 through raw Appium; Maestro's \shcmd{stopApp} did the same in 2 of 10 runs. On the iOS
simulator, idb's swipe often had no effect (2/10 passed raw, 7/10 through ios-simulator-mcp), and its scroll to a
label passed 2 of 10 times. On the real iPhone, raw Appium's \shcmd{terminateApp} again reported success while the app
kept running, once. For an agent, a false success is worse than a failure: it moves on, and the next steps act on a
state it does not know about.

\paragraph{RQ5: Setup and footprint.} The \looktap{} CLI was ready to use in 0.5--0.9~s on the simulator and emulator, and
5.7~s on the real iPhone. Appium and Maestro needed 17--29~s on the simulator and
emulator, and peaked at up to 660~MB of memory on iOS; on Android, Maestro MCP and mobile-mcp peaked at 1.4--1.6~GB.
idb and adb were the lightest. MobileBuildMCP's tool definitions are 224~KB, which an agent receives in every
session; the \looktap{} CLI adds none.

\section{Discussion}
\label{sec:discussion}

\paragraph{Calls matter more than milliseconds.} Per-call latency differences between tools were mostly below one
second, while the call counts differed by more than a factor of three. Under any realistic round-trip time, an interface
that lets an agent act on what it just read, and see the result in the same call, saves more time than a faster
device driver. Tool builders for agents should measure calls and bytes returned alongside latency.

\paragraph{Returning the screen has a price.} Folding the observation into the action (P3) removes calls but adds a
wait for the screen to settle. On simulators that wait is short. On a real iPhone, where XCUITest is slow to report a
stable screen, it was 6--11~s per tap, and it made the \looktap{} MCP the slowest tool there. Making that wait adaptive is
the clearest improvement for \looktap{}.

\paragraph{A tool should not report what it did not check.} The silent failures in RQ4 come from tools that report a
command as sent rather than as done. Checking the effect costs time; \looktap{}'s fill was 1.3~s slower than
ios-simulator-mcp's on the simulator because it reads the field back. We think that trade is right for agents, which
cannot see that a step went wrong unless the tool tells them.

\paragraph{Text is not enough everywhere.} A text screen depends on the accessibility tree. Custom-drawn views,
games, canvases and some web content expose few or no labels. \looktap{} handles part of this by probing web content and
by tapping at coordinates, and agents can still open a screenshot, but such apps need the visual approaches used by
multimodal agents~\cite{zhang2023appagent,wang2024mobileagent,yang2023som}.

\section{Threats to Validity}
\label{sec:threats}

\paragraph{Author bias.} The author of \looktap{} wrote the benchmark, the scenario and every adapter for the other tools,
and \looktap{} was developed against the same app. A different adapter could make another tool faster or need fewer
calls. To limit this, the oracle is independent of every tool, failures were never re-run, every re-run for a
benchmark fault is listed with its reason, and the adapters, harness and raw data are public so that other tools'
authors can correct them.

\paragraph{Agent-time model.} Agent time is computed from Eq.~\ref{eq:agent} with a fixed $c$, not measured with a
real agent. It ignores the extra model latency that more context causes, which would widen the differences, and it
ignores whether a real agent would choose the same calls. We show the ranking is not sensitive to $c$ above 0.3~s,
but an end-to-end study with real agents and real tasks is future work.

\paragraph{Scope.} The scenario covers one system app, Settings, on four devices and one Mac. Third-party apps, React
Native and Flutter apps, and web views may behave differently. The simulator and emulator runs used \looktap{}~0.2.1, and
the phone runs 0.4.0; later versions were not re-measured. The Mac had other applications open; every tool waited
for the same idle level before it started.

\paragraph{Versions.} The other tools are fast-moving open-source projects. Our results describe the versions we
measured and may not hold for later ones.

\section{Related Work}
\label{sec:related}

\paragraph{Mobile GUI testing.} Automated test input generation for Android has a long history, from random testing
with Monkey to model-based and search-based tools such as DroidBot~\cite{li2017droidbot} and
Sapienz~\cite{mao2016sapienz}; Choudhary et al. compared many of them~\cite{choudhary2015}. These tools generate
inputs to explore an app. \looktap{} instead gives an external agent a way to perceive and act, and leaves the decisions
to the agent. Industrial frameworks such as Appium~\cite{appium}, Maestro~\cite{maestro}, XCUITest and UI Automator
serve test authors; \looktap{} uses the latter two as its back ends on real devices.

\paragraph{LLM agents on phones.} Recent work uses LLMs to operate phones for users or for testing.
AppAgent~\cite{zhang2023appagent} and Mobile-Agent~\cite{wang2024mobileagent} use screenshots and visual grounding;
AutoDroid~\cite{wen2024autodroid} combines an LLM with app-specific knowledge; GPTDroid~\cite{liu2024gptdroid} uses an
LLM to drive GUI testing. Benchmarks such as Android in the Wild~\cite{rawles2023aitw},
AndroidWorld~\cite{rawles2024androidworld} and OSWorld~\cite{xie2024osworld} measure agent task success. These
systems are agents; \looktap{} is the interface an agent uses, and could serve as the perception and action layer for them
on both iOS and Android.

\paragraph{Agent-computer interfaces.} SWE-agent showed that an interface designed for an agent, with concise output
and guarded actions, improves agent performance on software tasks~\cite{yang2024sweagent}. \looktap{} applies the same
idea to mobile devices. MCP~\cite{mcp} standardises how agents call tools, and several mobile MCP servers have
appeared~\cite{mobilemcp,appiummcp,iossimmcp,mobilebuildmcp}; we compare against all of those we could run.

\section{Conclusion}

Agents that build mobile apps need to use them, and the cost of doing so is set mostly by how many calls each step
takes and how much each call returns. \looktap{} reads a screen as about one kilobyte of text, acts by label without
guessing, returns the next screen with the action, and checks that the action happened. Across four devices and nine
tools, it returned one to two orders of magnitude less text than the alternatives and had the lowest modelled agent
time, while raw device speed was close. The benchmark also found tools that report success for actions that did not
happen. Future work is an end-to-end study with real agents on real apps, and an adaptive settle wait for real iPhones.

\paragraph{Availability.} \looktap{} is open source (AGPL-3.0) at \url{https://github.com/lakpriya1s/looktap} and on npm as
\shcmd{@looktap/cli}. The benchmark harness is in \shcmd{bench/} of the repository, and the raw results for every device
are in \shcmd{bench/results/}.

\begin{acks}
The author used an AI assistant to help draft and edit the text of this paper. All results come from the author's
own benchmark, and the author checked every claim and is responsible for the content.
\end{acks}

\bibliographystyle{ACM-Reference-Format}
\bibliography{refs}

\end{document}